\documentclass[referee,a4paper,12pt,traditabstract]{jswsc} 

\usepackage{graphicx}
\usepackage{txfonts,makecell}
\usepackage{subfigure}
\usepackage{epstopdf}
\usepackage[displaymath,mathlines]{lineno}
\usepackage[authoryear,round]{natbib}
\usepackage[backref]{hyperref}
\usepackage{url}

\hypersetup{colorlinks=true,citecolor=cyan,urlcolor=cyan,linkcolor=blue}

\begin{document}


   \title{Sunspot records at Specola Solare Ticinese in Locarno}

   
   \titlerunning{Sunspot records at Specola}

   \authorrunning{Ramelli and Cagnotti et al.}

   \author{          R. Ramelli\inst{1}
          \and
M. Cagnotti
          \inst{2}
          \and
          M. Gatti\inst{3}
          \and
          M. Bianda\inst{1}
          \and
          A. Manna\inst{2}
          }

   \institute{
             Istituto ricerche solari Aldo e Cele Dacc\`o (IRSOL), Universit\`a della Svizzera italiana (USI), Faculty of Informatics, via Patocchi 57, CH-6605 Locarno\\
             \email{\href{mailto:renzo.ramelli@irsol.usi.ch}{renzo.ramelli@irsol.usi.ch}}
             \and
             Specola Solare Ticinese, via ai Monti 146, CH-6605 Locarno\\
              \email{\href{mailto:cagnotti@specola.ch}{cagnotti@specola.ch}}
            \and
            Istituto Statale di Istruzione Superiore (ISIS) " Valceresio ", Via Roma 57, I-21050 Bisuschio (Varese)
             }

  \date{Received January 31, 2026; accepted December 2, 2026}

 
  \abstract{Since 1957 the Specola Solare Ticinese observatory {in Locarno} has collected photospheric observations for the determination of the Sunspot Number.
{ Here, we present the results of} a recent archiving and digitization project aimed at preserving and disseminating the observational data, {including} a sunspot group database created and published online. Among other information, the database incorporates the values of two different counting methods: the weighted counting method taught to the Specola's former observers by Waldmeier and the unweighted counting method applied additionally at Specola since 2014, which became the reference after the 2015 revision that led to a new version of the International Sunspot Number. {The unweighted counting was applied to the archived and digitized past sunspot drawings. We present the resulting data for the period 1981-2025 and we compare the data obtained by the two counting methods. 
 We report that the inflation factor produced by weighting decreases at high solar activity and that it is on average 1.147. In addition we found that the dependence of the inflation factor on the sunspot number is quite irregular at low sunspot number values.}   
 }


   \maketitle

\section{Introduction}


   The monitoring of solar magnetic activity through the observation of photospheric sunspots  allows us to study the long-term behaviour of solar cycles  and the interactions between the Sun and the terrestrial environment. The main scientific objective of the Specola Solare Ticinese  observatory {in Locarno} is to systematically collect direct observations of sunspot groups and individual sunspots by counting the spots and groups to determine the Sunspot Number (SSN) 
   {\citep{ref2,SILSO_Sunspot_Number,ref4}}, with the aim of quantitatively assessing photospheric activity. This research is situated within the framework of an effort in long-term monitoring  of solar activity, spanning over centuries, which began with the first Galilean observations and has developed in its current form since the mid-19th century {\citep{wolf1870, wolf18,chatzistergos25}}. 

{The introduction of the sunspot observation method devised by Rudolf Wolf, director of the {federal observatory under the Polytechnikum in Zurich}, initiated a line of quantitative research that was continued by his successors (Alfred Wolfer, William Brunner, and Max Waldmeier). This allowed for a temporal reconstruction of the solar cycle based on a single parameter: the Wolf number, 
which is determined by the empirical formula
\begin{equation}
\label{eq:ssn}
    R = k (10g + s), 
\end{equation}
where g is the number of groups and s is the number of individual spots. 
The coefficient k allows for the scaling of data from different observatories.
From the statistical combination of the Wolf number obtained by many observers and by calibrating it in order to achieve long-term observer-independent homogeneity, 
it is possible to derive the International Sunspot Number (SSN).}
The SSN represents {a solar activity index} with interdisciplinary applications, ranging from solar physics and space weather to climatology {\citep{ref8,kopp25}}. It serves as a primary benchmark for the validation and calibration of solar dynamo models \citep{charbonneau20}. By simulating the complex, non-linear magnetohydrodynamic processes that drive solar activity from within the Sun’s interior, these models aim to provide predictive insights into future solar cycles {\citep{petrovay20}}. The impact of the SSN is substantial, with more than 100 publications annually referencing the series. The study of the SSN is also important because of its close correlation with the Total Solar Irradiance (TSI) \citep{ref8}, which is essential for determining the extent to which solar radiation fluctuations can influence global temperature trends {in Earth climate}. 

The continuity of observations is fundamental, as it allows climate and space-climate models to be calibrated on the basis of observations collected  since the beginning of the 17th century {\citep{hayakawa24}}. One of the central themes of the research concerns overcoming inconsistencies in historical series, with particular reference to the different possible methods of counting sunspots \citep{munoz19}. The different practices may have generated a systematic anomaly in the data, the influence of which on the overall count have been recently investigated \citep{ref2, ref3, ref4, ref6, ref7, ref9, ref16}.

Due to discrepancies between reconstructions of solar activity using different methods, the critical review of historical series has become a major scientific challenge {\citep{munoz19}}. Starting in 2011, the solar physics community undertook a critical review of historical series which, through four workshops, led to the {release} of a 2.0 version of the {International Sunspot Number (SSN v2.0)} in 2015 to correct the inhomogeneities that have been found in the whole data series \citep{ref2, ref3}.
{After the global revision of the SSN, this endeavor remains an active area of research. Specifically, a specialized expert group convened at the International Space Science Institute (ISSI) in Bern has been dedicated to this task in recent years \citep{ref4}}. 

The Specola Solare Ticinese has played an important role in this recalibration process.
{Its sunspot records were used as one of the backbones of the sunspot number series \citep{svalgaard16}}. {In addition, the Specola provided the data needed to compare the unweighted and the weighted counting methods. The unweighted counting method, { which was introduced by Wolf together with the formula appearing in Equation \ref{eq:ssn} and nowadays considered as the standard one by the community,} counts each sunspot as a single spot independently of its size.  The weighting method assigns integer but variable values based on the size and morphological complexity of the spots: 1 for the smallest point-like spots, 2 for larger spots, 3-4 for spots with a penumbra and one umbra, and 5 and above for spots with multiple umbrae. The method also includes the selective omission of the smallest short-lived pores. So, this method does not only act to increase the counts but also decreasing them, though to a lesser extent. This weighting method was first described by \citet{waldmeier48} and { applied at that time in the observatories under Waldmeier's direction
in Zurich, Arosa and the Specola in Locarno \citep{ref5}}. { Almost all other sunspot observing stations in the world always kept Wolf's standard counting method, even nowadays.}
Insights in the transition from the unweighted to the weighted counting at the Zurich observatory are given by {\citet{2021SoPh..296..137C}}, who reports that this method was already used to some extent in Zurich before  Waldmeier in the observing group of his predecessor William Brunner but not at the time when Alfred Wolfer was active. 

Since the SSN determination is still based on visual observations and counting of sunspots, the internal homogeneity of the series of measurements is recognized as fundamental and the counting method is a critical component {\citep{mathieu19}}. 
{ Considering that Zurich first and then Locarno served as reference station of the SSN guaranteeing the long-term homogeneity of the SSN series, the study of the consequences of the transition from one counting method to the other has become critical. In particular it is very important to understand how weighted counts may introduce a bias relative to the Wolf's standard unweighted counts implemented over the entire first part of the Zurich series. To this end,} the Specola first introduced double counting into its activities: since 2014, observers have been performing both weighted and unweighted counts, which are then reported to the WDC-SILSO. 
In addition, the Specola has initiated a retrospective unweighted sunspot recounting program from the Specola sunspot drawings \citep{ref15}. 

 { In Section 2, a description is provided of the observations obtained at the Specola}, while Section 3 presents an archiving and digitization project of the data observed at Specola. The products of the project include a sunspot group database where the observational data are reported including both weighted and unweighted counts. { In Section 4 we further investigate the quantitative differences between the different ways of counting.}

The main purpose of this article is to describe the observational dataset collected at Specola, the different procedures used for the sunspot counting and their implications by comparing them quantitatively.}

\section{Observations at Specola Solare Ticinese} 

\subsection{History and context}

The Specola Solare Ticinese was founded in Locarno-Monti by Max Waldmeier, professor of solar physics at the Swiss Federal Institute of Technology (ETHZ) and at the University of Zurich,  in 1957, coinciding with the International Geophysical Year (IGY), as an external observing station of the ETHZ astronomical observatory. The choice of geographical location was influenced by the observing experience of Karl Rapp, a retired engineer, an enthusiastic amateur solar observer and correspondent of Max Waldmeier, who lived in Locarno \citep{ref5}. Indeed the site of Locarno-Monti guarantees a high number of sunny days per year, an indispensable element for the continuity of the global database, allowing for the integration of data during periods when cloud cover prevented observations from Zurich. During the 1960s, an average of 310 observing days { were recorded per year at Specola, each with a single daily sunspot drawing}. 

A fundamental institutional transition occurred in 1981 upon Waldmeier’s retirement: the ETHZ removed the determination of solar activity from its scientific programs, leading to the transfer of the world data center responsibility to {the Solar Physics Department of the Royal Observatory of Belgium \citep{ref13, ref5}. The new data center was} named the SIDC (Sunspot Index Data Center) which later evolved into the current WDC-SILSO (World Data Center for the Sunspot Index and Long-term Solar Observations). 

On that occasion, the Specola became an independent observatory under the management of the Associazione Specola Solare Ticinese (ASST) and assumed the role of "pilot station" {\citep{clette07}} for the WDC-SILSO international network, which today coordinates approximately 80 observatories worldwide. This role { of Specola} is important for ensuring the stability of the reduction coefficient $k$ and the homogeneity of the global historical series. Notable historical figures include Sergio Cortesi, who conducted observations for 65 years and produced over 11'000 drawings of the Sun with over 64'000 sunspot groups, and Araldo Pittini. They were both hired by Waldmeier as assistants and observers, with a role similar to that of assistants at the Zurich observatory. The longevity of Cortesi's observational career has been important for the stability of the k factor, serving as a human bridge between the Zurich and Brussels eras \citep{ref3, ref5}. Sergio Cortesi was the director and principal observer of the Specola Solare Ticinese from 1981 to 2010, with the collaboration of Andrea Manna and Michele Bianda. Since 2011 the director of the Specola Solare Ticinese has been Marco Cagnotti,  with continued collaboration from Manna and Bianda. The full observer list is provided in Table \ref{tab:observers}.
\begin{table}[h]
\centering
    \begin{tabular}{|l|l|c|l|}
\hline
 Observer & { Period of activity} & Number of obs.\\
\hline
Sergio Cortesi&  1957-2021 &10979 \\ 
J. Jzsák& 1957-1958 & 49 \\ 
Rolf Schmid& 1957 &  56\\  
Araldo Pittini& 1958-2001$^*$  & 3475\\
Roberto Cortesi& 1980-1983  & 148\\
Michele De Lorenzi & 1981-1983  & 8\\ 
Marco Cortesi& 1982-1989  & 468\\  
 Michele Bianda & 1983-present & 685\\
 Andrea Manna& 1989-present & 1750\\ 
  Edy Alge & 1994-2001 &27 \\ 
Elena Altoni &2002-2007  & 46 \\  
Renzo Ramelli& 2003-2011  & 41\\ 
Marco Cagnotti & 2006-present  & 2737\\ 
Anna Cairati& 2009-2011  & 11 \\

 \hline
    \end{tabular}
  \\[2mm]  $^*$ {Pittini observed regularly until 1980 and during short periods as substitute in 1998 and 2001.} \\[2mm]
    \caption{Observer list with the period of activity {and the number of observations carried out until the end of 2025}.}
    \label{tab:observers}
\end{table}

\subsection{Methodology} 

The counting methodology follows the Zurich protocols as taught by Waldmeier to his assistants Cortesi and Pittini. Observations are carried out using a Zeiss Coud\'e refractor (aperture 150 mm, focal length 2250 mm), stopped down to 80 mm. {The reduced diameter was defined empirically by optimizing the visual perception of photospheric structures, possibly by reducing the effects of {atmospheric} seeing and by improving the contrast perception.} 
{ The observing technique employed consists of projecting the integral light solar disk image onto a paper sheet, which is secured using magnets to a metallic plate located in the focal plane. Printed on the paper sheet is a circle with a diameter of 250 mm, matching the size of the solar disk image. The observer aligns the paper sheet parallel to the solar axis using a protractor scale drawn on the metallic plate, setting the angle according to an ephemeris table. Once the sheet is fixed, the observer performs a second verification of its orientation: the telescope pointing is arranged so that a sunspot is imaged at the center of the printed circle, then it is slewed East/West around the Earth's polar axis. In this way, the observer measures the angular difference $\Delta p$ between the Earth's equator and the solar equator with an accuracy of $\pm 1^\circ$. This $\Delta p$ value is marked on the paper sheet and compared with the solar pole position angle $p_0$ obtained from the ephemeris. After completing the sunspot drawing, the observer traces a line representing the solar polar axis.}

\begin{figure}
   \centering
   \subfigure{\includegraphics[width=0.8\columnwidth]{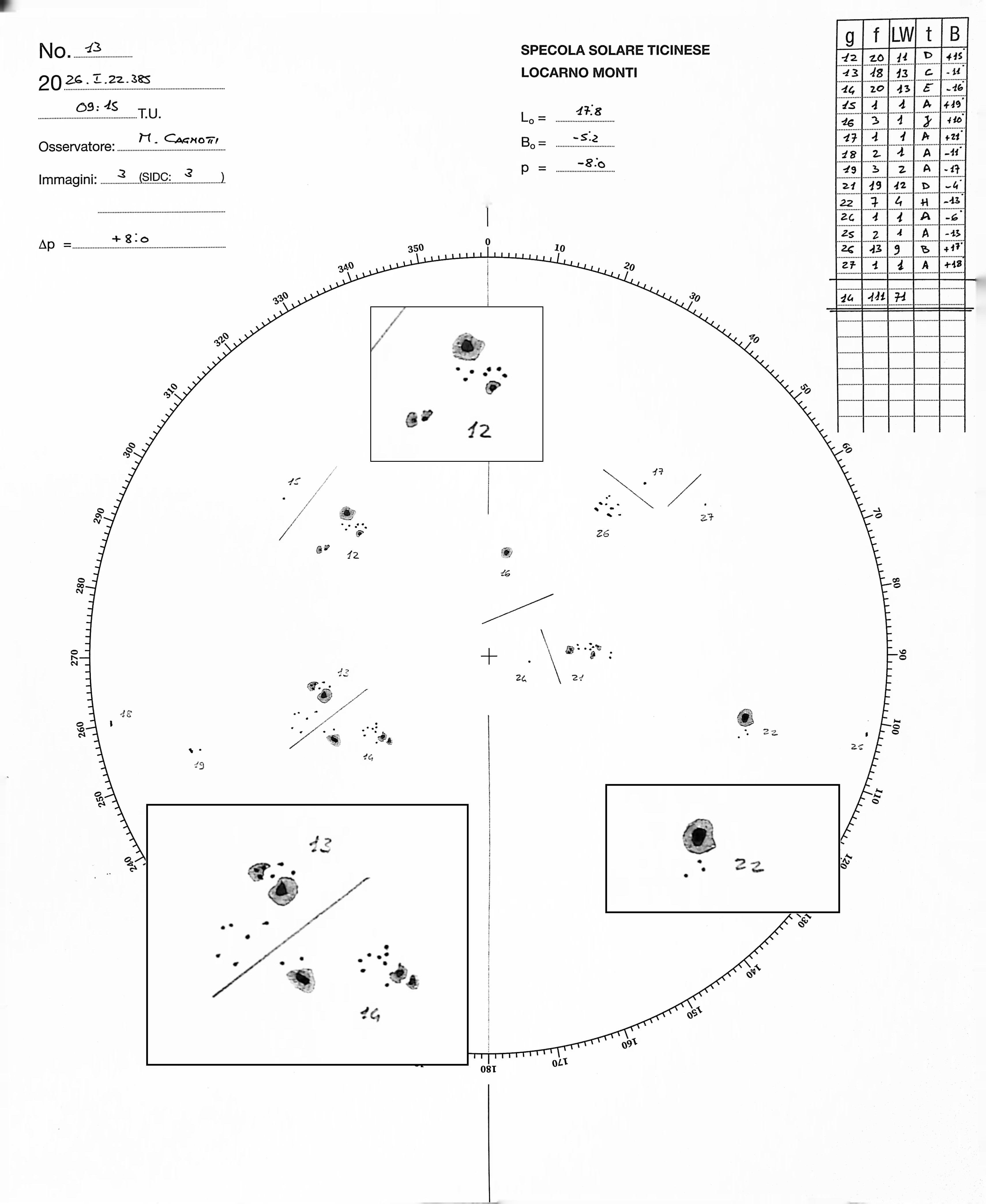}}
   \caption{\label{fig:drawing} \small Example of sunspot drawing done at Specola Solare Ticinese. Enlargements are not part of the original drawing. {The image is mirrored.}} 
   \end{figure}

The observer draws the sunspot groups directly on the projected {mirrored} image (Figure \ref{fig:drawing}). { When seeing is good enough (in most cases), the {sunspots} are recorded with enough fine details} for the morphological analysis of sunspots and for the determination of their heliographic position. { The sunspot counting is usually performed on the completed drawing, away from the telescope, thus without referring to the live projected image.}

Following the method applied and described by Max Waldmeier and his colleagues in Zurich {\citep{waldmeier48, ref17}}, since the commissioning of the Specola Solare observatory, the observers applied {the weighted counting system described in the introduction}. While accurate for morphological description, this system introduces mathematical complexities when comparing data from different eras. Thus, in 2014 it was decided to apply additionally the unweighted method of counting, { considered as the standard one}, in which each sunspot is counted individually, regardless of its size and morphology (for more details see section \ref{sec:unweighted}).

Furthermore, the Specola’s observers determine the sunspot typology according to the Zurich classification (classes A to J) \citep{zurich-classification} and the heliographic latitude measured using Stonyhurst disks.  

\subsection{Product} 

The main goal of the Specola's activity is not only to produce detailed visual maps through manual drawings, but also to systematically extract the daily count of sunspot groups and spots. Each observation sheet serves as a scientific record, recording the date and time, the observer's name, a qualitative assessment of the seeing (scale 1–5, from best to worst\footnote{ This seeing scale was used also by Waldmeier and his predecessors in Zurich. It is known also as Kiepenheuer scale since it was a standard quality scale used in most observatories in Germany in the mid-20th century.  
Note that it is inverted with respect to the one used at SILSO where 5 is the best quality and 1 the worst.}), and solar parameters at the time of observation. For each group of spots, the following are indicated: the {group identifier (an incremental number attributed in the chronological order of first appearance)}, the weighted count, the unweighted count, the Zurich classification of the group, and the latitude {determined by the observer using the Stonyhurst disks}. Total group numbers, total weighted counts, and total unweighted counts are also recorded. \citep{ref5, ref11}.

Afterwards, the responsible operator, not necessarily the same person as the observer, digitizes the drawing and checks the correctness of the metadata. Then the drawing is analyzed  with the DigiSun software \citep{ref1}, originally developed by WDC-SILSO for semi-automatic data extraction of the Carrington heliographic coordinates, the dipole and its orientation, and the total area (expressed in millionths of the solar hemisphere).
The digital extraction via DigiSun is a rigorous process that ensures the traceability of every measurement.
When using DigiSun, the first step is to perform the coordinate calibration by clicking on the two poles on the zoomed-in image. Then the heliographic latitude and longitude are measured for all groups by clicking { on the visually estimated center of the group, based on the distribution of sunspots and their size. The magnetic dipole associated with the group is then measured by clicking on the two main spots or spot clusters marking the overall dipole.} Finally, to determine the area of the sunspots, the operator interactively 
checks and selects the pixels corresponding to the umbra and the penumbra on the zoomed-in image shown on the screen.
Since 2019 all these data have been {inserted directly by DigiSun into the MySQL-database} and most of them are published directly on the Specola Solare website.\footnote{\url{https://www.specola.ch}}

\section{Archiving and digitization project of the observational data} 

\subsection{Archival and digital scanning}

In order to preserve the observational heritage, a five-year archival and digitization project was completed between 2018 and 2023 by Specola in cooperation with the ETH Zurich University Archives (HSA) \citep{ref11}. The observational records collected at the Specola Solare Ticinese were transferred to the HSA. In particular the sunspot drawings acquired since 1981 were brought to the HSA, cataloged,\footnote{HSA archive reference: Hs 1304.5 and Hs 1304.6} and archived together with the drawings collected during the time when Specola observatory was managed by ETH Zurich (1957-1980). Furthermore the sunspot drawings underwent a professional scanning at the HSA DigiCenter. The digital scanning of {all} 11963 Specola's drawings {acquired in the period 1981-2019 and 7378 in the period 1957-1980}  were included in a larger digitization project { carried out independently by HSA}
that allowed the digitization of many other important historical documents produced at the federal observatory in Zurich since Rudolph Wolf's era, among them {all} sunspot drawings made at ETH Zurich by Wolfer and successors and all other drawings that were sent to Zurich by the collaborating observatories. 
As a result, many interesting historical documents related to photospheric structures were digitized, including e.g. the ones analyzed by \citet{2021SoPh..296..137C}. 

The digitized documents are published on the e-manuscripta.ch platform\footnote{\url{https://www.e-manuscripta.ch/zuthsa/nav/content/1551755?s=date}}, and each file is associated with a DOI (Digital Object Identifier), ensuring the citability and permanent scientific integrity of the data. Digitization not only preserves the image despite the physical deterioration of paper, but also allows researchers worldwide to access details previously consultable only on-site, such as the fine structure of penumbrae and the spatial distribution of sunspots within complex groups.

{The digitization of the most recent drawings is managed directly by Specola and they are published online daily\footnote{\url{https://www.specola.ch/e/drawings.html}}.}

\subsection{Database Description} 

Another digital product of the digitization project at Specola Solare is a Sunspot Group Database. This consists of a MySQL database hosted on a local server. The most important data are publicly accessible from a web interface,\footnote{\url{https://sunspots.irsol.usi.ch}} that allows users to browse the data and the digitized drawings. The interface {also allows us} to extract data as a CSV table which is also published on the Zenodo public repository  \citep{ref10}. The CSV table presents a list with a row for each group of sunspots for each day of observation.  The information contained in the CSV file is listed in Table \ref{tab:csv}. {It is important to note that the unweighted sunspot counts of the groups observed before July 2014 { were} obtained retrospectively by several contributors as described in Section 4.1. Possible inconsistencies or personal biases introduced during the final measuring step are assessed and discussed in the same section.}

\begin{table}[h]
\small
    \centering
    \begin{tabular}{|l|p{8.8cm}|l|}
  \hline
  Field name&Description & Source \\
  \hline
    date & Date of the sunspot drawing & \scriptsize (a)\\ 
    time& Time of the sunspot drawing & \scriptsize (a)\\ 
    observer & Observer number (see Table \ref{tab:observers}) &  \scriptsize (a) \\ 
    seeing & {Seeing quality(grade {from} 1 (bad) to 5 (good), according to SILSO convention)}& \scriptsize (a)\\ 
    group nr.& Incremental sunspot group number (starting from the beginning of the year) &  \scriptsize (a)\\ 
    sunspot count& Unweighted sunspot count & \makecell[tl]{\scriptsize (d) 1957-1980 (in progress)\\ \scriptsize(b) Jan 1981 - 28 Jun 1993\\\scriptsize (c) 30 Jun 1993 - Dec 1994\\\scriptsize (b) Jan 1995 - Dec 1995\\\scriptsize (c) Jan 1996 - 21 Mar 2014\\ \scriptsize (b) 24 Mar 2014 - Jul 2014\\ \scriptsize (a)  Aug 2014 - present} \\
    \small weighted spot count & Weighted sunspot count &  \scriptsize (a) \\
    type& Zurich classification of the sunspot group &  \scriptsize (a) \\
    latitude& Latitude (float) of the sunspot group, determined with the DigiSun software & \makecell[tl]{ \scriptsize  \scriptsize (d) Jun 1957 - Dec 1980
   \\ \scriptsize (d) Jan 2002 - present} \\ 
    longitude& Carrington longitude (float) of the sunspot group, determined with the DigiSun software & \makecell[tl]{ \scriptsize   (d) Jun 1957 - Dec 1980\\ \scriptsize (d) Jan 2002 - present} \\
    manual latitude & Latitude (integer) of the sunspot group, determined by the observer using the Stonyhurst disks &  \scriptsize (a) Jan 1981 - present \\
    manual longitude& Longitude (integer) of the sunspot group, determined by the observer using the Stonyhurst disks&  \scriptsize (a) Jan 1981 - Dec 2001 \\
    scan URL & URL link to the file of the digitized image of the sunspot drawing& \\
    ETH signature& Drawing-specific signature of the ETH Zurich University Archives&\\ 
    DOI& Digital object identifier of the digitized drawing file, if available on the e-manuscripta platform &\\
    last update & Timestamp of the last update made to the drawing data &\\
    \hline
    \multicolumn{2}{|l|}{ Source:} \\ \cline{1-2}
    \multicolumn{2}{|l|}{\scriptsize (a)    data determined by the observer at the time of drawing}\\
    \multicolumn{2}{|l|}{\scriptsize (b)    data determined by the students of ISIS Valceresio in Bisuschio (Varese, Italy) }\\
    \multicolumn{2}{|l|}{\scriptsize (c)    data determined by Francesca Marenzi }\\
    \multicolumn{2}{|l|}{\scriptsize (d)    data determined by Marco Cagnotti}\\
    \cline{1-2}
   \end{tabular}
    \caption{Fields reported in the CSV table extracted from the Sunspot Group Database.}
    \label{tab:csv}
\end{table}

Through the database, it is possible to reconstruct the evolution of every single sunspot group {throughout the period over which it remained} visible on the solar disk. Each record in the database is linked directly to the digitized image of the original drawing via the DOI, enabling immediate cross-verification between the extracted data and the original visual observation.

\section{The Unweighted Recounting} 
\label{sec:unweighted}

{ As outlined in the introduction, Specola Solare Ticinese initiated a retrospective program to perform unweighted sunspot recounts from original solar drawings obtained prior to August 2014, when routine unweighted counting by the primary observer was not yet systematically implemented.
The recounting of sunspots recorded in each group for the 1993–2014 period was carried out at Specola between 2014 and 2016 from the original drawings by Francesca Marenzi.
Similarly, the sunspot groups covering the 1981–1995 period were recounted within the framework of an educational project coordinated by Prof. Mario Gatti. Between 2014 and 2019, students from the Istituto Statale di Istruzione Superiore (ISIS) Valceresio in Bisuschio (Varese, Italy), organized into working groups, performed the recounts using digitized versions of the original drawings. This initiative also incorporated a validation check based on a secondary recount procedure, detailed below.
Prior to launching this project, Prof. Gatti acquired specific training in sunspot drawing and counting techniques during two summer periods at Specola. In 2008, he began conducting regular solar observations in Bisuschio, subsequently collaborating with the World Data Center SILSO (WDC-SILSO) from 2010 to 2020 as an external observing station (station code Vl258). The educational program encompassed practical observing activities, including direct solar observations, drawing preparation, and daily sunspot counting, supervised continuously by Prof. Gatti.
Finally, the retrospective recount of the drawings covering the 1957–1980 period has been managed by Marco Cagnotti since 2023. This phase is currently ongoing, with completion planned by end of 2026.}

\subsection{Validation of the unweighted recounting}

\begin{figure}
   \centering
   \subfigure{\includegraphics[width=0.8\columnwidth]{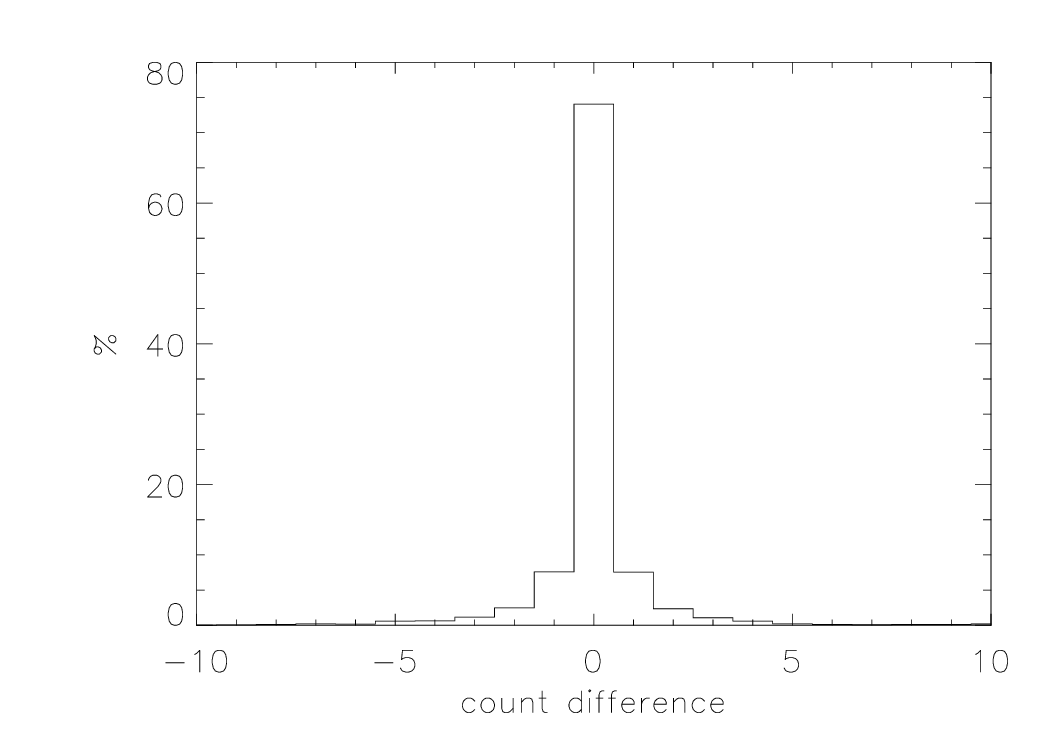}}
   \caption{ \label{fig:hist} \small Histogram showing the difference between  the second {unweighted} counting obtained during the validation test and the first {unweighted} counting.} 
   \end{figure}

Considering the involvement of many actors in the retrospective unweighted sunspot recounting, we decided to perform a validation test. Therefore, after the ISIS students had completed the unweighted counting on the sunspot drawings of their assigned period, they { were asked} to perform a { second counting} to a randomly selected sample of drawings covering the period from 1981 through September 2017. For this task a dedicated web-interface was developed, that randomly displayed on the screen a drawing at high-resolution, and an online form to be filled with the counts, without showing the results of the previous count. { The interface was designed to select only drawings that had not yet undergone a second counting}. The double {unweighted} count involved 3825 sunspot groups (corresponding to 6.8\% of the total acquired in the same period). The difference between the second {unweighted} counting and the first {count} is shown in the histogram in Figure \ref{fig:hist}.
74\% of the counts are coincident and 94\% have a difference smaller than 2. The counts with a difference larger than 5, corresponding to 1.7\% of the cases, were further investigated. {From these, a sample of 68 cases was selected and carefully analyzed in order to find the reason. In 49\% of the cases, the mismatch was due to a different evaluation of complex structures with irregular sunspot shapes { and a relatively large total number of sunspots}. In 27\% of the cases the disagreement was judged to be caused by typing errors. 3\% of the mismatch could be due to a group exchange, while for the remaining cases no satisfactory explanation could be found. {Typing error and group exchange were often found also when the total counts were relatively small}.  
The validation analysis can be applied also separately to the period during which the first recount was performed by Francesca Marenzi and the period during which the unweighted count was performed directly by the observer (after August 2014). The coincidence of the counts appears in 79\% of the cases in the comparison with the counts of Francesca Marenzi and in 87.6\% of the cases in the comparison with the direct counting by the observer. {This last result could be explained by the fact that the observer himself is less subject to errors since he typically handles the counting on a single drawing per day and directly on the sheet, while the students at ISIS have to settle into a routine and on the screen. They are therefore more susceptible to fatigue. { Familiarity with the tracing style of the original observer of the drawing may also play a role. The observers may also be better able to interpret their own drawings than others.}
Marenzi had the advantage that she could count directly on the drawing sheet.  Furthermore she handled many more drawings than any individual ISIS students and she had therefore more experience, which may have helped her make fewer errors. 
}

In any case all histograms analyzed appear reasonably symmetric. This suggests that the counting errors do not introduce a detectable systematic bias.

\subsection{Analysis of the unweighted counting results}

The unweighted recount of the sunspots on the drawings allows an analysis to be performed with increased statistics than the one presented by \citet{ref15} {and \citet{ref2}. 
We limit the discussion and analysis here to the period 1981-2025 since 
the unweighted counting in the period 1957-1980 is still in progress and is expected to be completed during the year 2026. Once the completion is achieved, it will be possible to  { analyze also} the period 1957-1980, when the Specola was managed by ETH Zurich { under the guidance of Waldmeier. A separate statistical analysis of the pre-1981 Zurich era, when the Locarno counts were guided by the reference counts performed by Waldmeier, could then allow us to assess for any difference with the post-1981 Locarno era, when Specola was run independently.}  

\subsubsection{Comparing unweighted and weighted counts}

In the following analysis we determine the local daily sunspot number with the weighted (${\rm SN}_w$) and unweighted (${\rm SN}_u$) counts present in the database, for the period 1981-2025 according to Wolf's formula \ref{eq:ssn}, by setting $k=1$.

  \begin{figure}
   \centering
   \subfigure{\includegraphics[width=0.75\columnwidth]{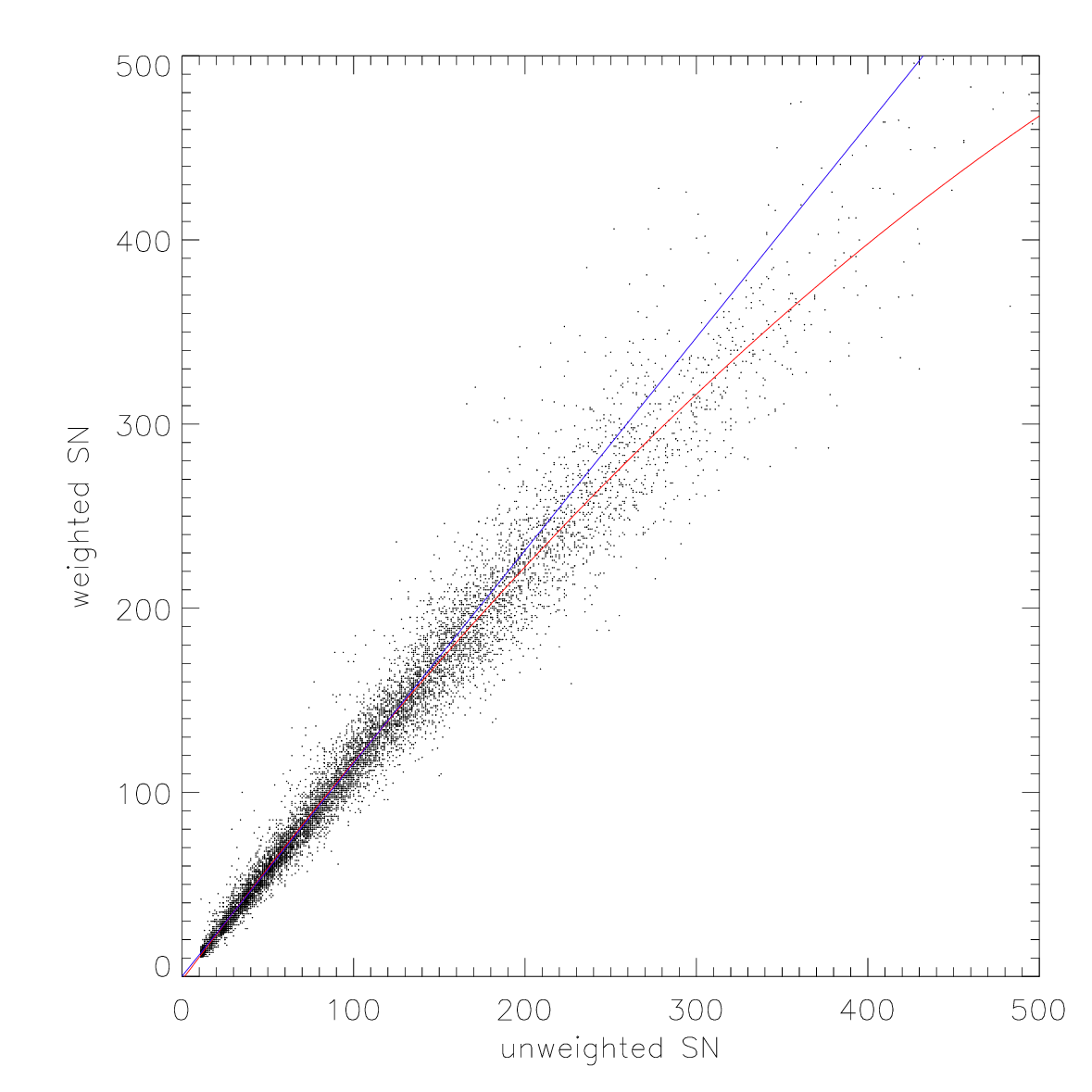}}
   \caption{ \label{fig:scatter} \small Scatter plot showing the correlation between the local sunspot number (SN) extracted from the unweighted and the weighted counts at the Specola in the period from 1981 to 2025. The blue {line shows} a linear regression for ${\rm SN}_u<150$ while the red line represents a quadratic regression on the whole dataset.} 
   \end{figure}
   
The scatter plot of the two quantities is shown in Figure \ref{fig:scatter}.
While \citet{ref2} found that a linear correlation describes well the relationship between the two quantities, our scatter plot appears approximately linear only for low SN values.
This is likely due to the fact that we have access to a larger dataset that includes periods where the Sun was more active than in the period studied in the cited article. 
The blue line in Figure \ref{fig:scatter} shows the linear regression calculated for ${\rm SN}_u<150$ which is given by
\begin{equation}{
{\rm SN}_{w} =  (0.21\pm 0.19) +  (1.156\pm 0.003) \cdot {\rm SN}_{u}
}.
\end{equation}
The red line represents the quadratic regression with the whole data set and is given by
\begin{equation}{
{\rm SN}_{w} =  (-1.88\pm 0.31) +  (1.243\pm 0.005) \cdot {\rm SN}_{u}
+ (6.10\pm 0.16) \cdot 10^{-4} \cdot  ({\rm SN}_{u})^2}.
\end{equation}
This quadratic regression follows better the trend at higher SN values with respect to the linear regression. 


Figure \ref{fig:kw} shows the value of the inflation produced by the weighting as a function of the local sunspot number ${\rm SN}_w$ deduced from the weighted counts from 1981 to 2025. On the vertical axis it is reported the inflation factor
 \begin{equation}
 k_w = \frac{{\rm SN}_w}{{\rm SN}_u}.
 \end{equation}
 The overall mean value of $k_w$ is 1.147 and its standard deviation 0.141.
   \begin{figure}
   \centering
   \subfigure{\includegraphics[width=1.\columnwidth]{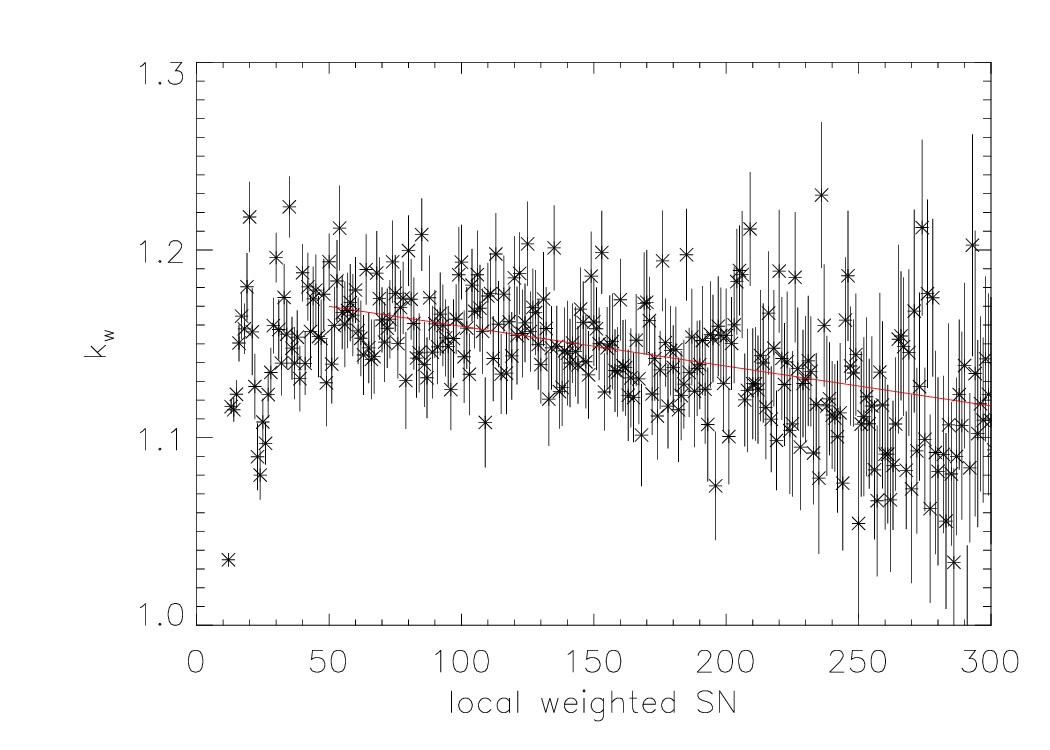}}
   \caption{ \label{fig:kw} \small Inflation factor $k_w$ as a function of the local weighted sunspot number. A linear regression is shown for sunspot number larger than 50.} 
   \end{figure}
 The resulting SN values between 50 and 100 are similar to those reported by \citet{ref2} in Figure 5. At higher SN values, however, the result is markedly different since in our result it is possible to see a quite clear decrease of the inflation factor with higher solar activity. 
 For ${\rm SN}_w>50$, we performed a linear regression and the fitted line is shown in red in Figure \ref{fig:kw}. The regression line is described by
 \begin{equation}{
 k_w = (1.181 \pm 0.004) - (2.12 \pm 0.23) \cdot 10^{-4} \cdot  {{\rm SN}_w}}.
 \end{equation}
 This decreasing effect can be explained by the fact that { in situations with very large activity, we are often faced with very complex configurations where, in addition to the large sunspots with penumbra, many small short-lived pores appear and are selectively omitted in the weighted counting. An enlightening example is reported} in Figure \ref{fig:largegroup} with two large groups observed on September 6$^{th}$ 1989 where the unweighted counts (67 and 114) were larger than the weighted counts
 (60 and 84). The same behavior is also observed for these groups in the observations of the previous and {following} days.
This decreasing effect is also compatible with the non linearity present in the scatter plot of Figure \ref{fig:scatter}. { We believe that the main reason for which \citet{ref2} did not see this decreasing effect, is that the analyzed period around the solar activity maximum that occurred in 2014, did not include a significant number of very high SN values as we could get in the previous large activity maxima.}

  \begin{figure}
   \centering
   \subfigure{\includegraphics[width=1.\columnwidth]{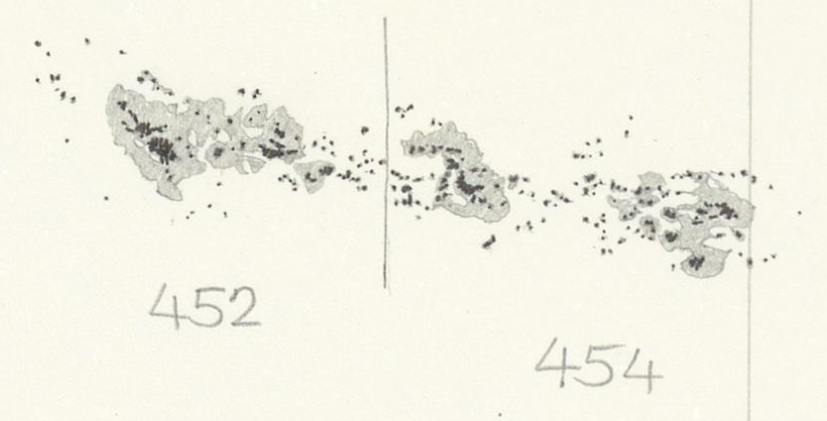}}
   \caption{ \label{fig:largegroup} \small Example of two large groups with many small short-lived pores observed on September 6$^{th}$ 1989. In this example the unweighted counts 67 for group 452 and 114 for group 454 are larger than the weighted counts 60 and 84 respectively. The vertical line in the center is separating the two groups, while the vertical line on the right is the central meridian.} 
   \end{figure}

For the low SN values, \citet{ref2} proposed a linear regression up to 50 to describe the increase of the inflation factor. This could look reasonable in a binned plot like the one shown by them. However, looking at our plot at higher resolution, we see that there are structures that cannot be well followed by a linear fit. In particular, one can remark a bump around SN=20 followed by a sudden decrease. 
This is more clearly visible in the zoomed-in plot reported in Figure \ref{fig:kw-zoom}.
The trend at low SN values is not surprising and can be well explained.
 The plot starts at ${\rm SN}_w=11$ corresponding to a single group with a single sunspot. Since the unweighted count cannot be lower than 11 either, in this case $k_w$ cannot be larger than 1. 
 The $k_w$ values increase strongly up to ${\rm SN}_w=13$, which includes cases of a single sunspot with a penumbra, typical of a J-type sunspot group. Then the $k_w$-value increases again up to  ${\rm SN}_w=20$, in relationship with an increase of complexity of the sunspot groups. Then starting from ${\rm SN}_w=22$, the cases include days when 2 groups with small sunspots are observed. This explains the decrease up to ${\rm SN}_w=24$.

  \begin{figure}
   \centering
   \subfigure{\includegraphics[width=1.\columnwidth]{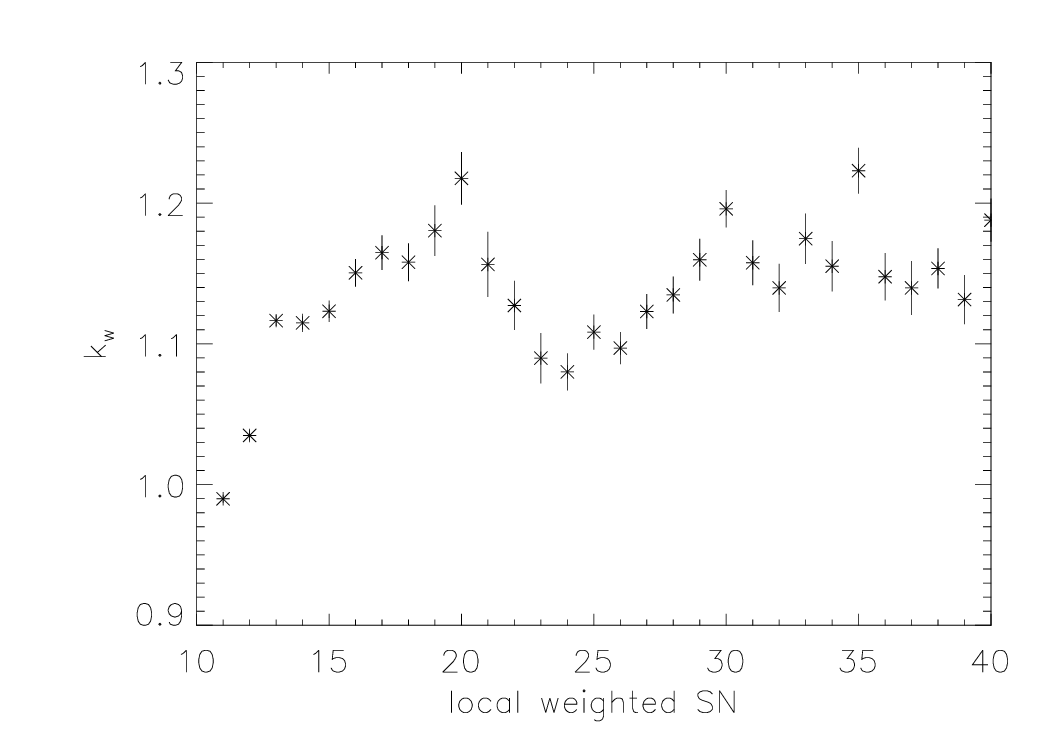}}
   \caption{ \label{fig:kw-zoom} \small Details of the same plot shown in Figure \ref{fig:kw} of the inflation factor $k_w$ as a function of the local weighted sunspot number for low sunspot numbers below 40.} 
   \end{figure}

 Considering that the work by \citet{ref2} was at the basis of the new revised version SSN 2.0 of the international sunspot number, we would suggest to better take into account the irregular behavior of the 
 inflation factor at low activity, for a recalibration of the historical data based on weighted counts like those obtained during the Waldmeier's era. This would be very important for
 an eventual new revision of the SSN. 
\label{sec:compare}

\subsubsection{Dependence of the inflation factor on sunspot group type}
 
Our sunspot group database also provides insight into the type of groups that  contribute most to the inflation effect of the weighting. In Table \ref{tab:type} we
report the average inflation factor generated by weighted counting and the corresponding occurrence frequency for each group type according to classification. In order to take into account the Wolf's formula (equation \ref{eq:ssn}), the inflation factor is calculated by comparing the quantities obtained after adding 10 to both counts.
One can see that the highest inflation is generated by the G group. This is not surprising if one considers that G-type groups are large bipolar groups containing no small spots between the main spots. The inflation is essentially absent for A and B type groups, since they are composed by small sunspots without penumbra. { It is also interesting to see that going from smaller and less complex bipolar groups with penumbra of type D to more complex and larger type E and F groups there is a slight decreasing trend, which is consistent with the findings discussed in Section \ref{sec:compare}.}
}

\begin{table}
\begin{tabular}{|c|c|c|}
 \hline
Group & Average {inflation} & Occurrence \\
type  & factor & \\
\hline
  A&  1.02& 18.2\% \\
  B&  1.00& 16.2\% \\
  C&  1.13& 21.4\% \\
  D&  { 1.19}& 16.7\% \\
  E&  { 1.16}&  3.8\% \\
  F&  1.15&  0.5\% \\
  G&  1.33&  1.6\% \\
  H&  1.24&  2.4\% \\
  J&  { 1.17}& 19.2\% \\
 \hline
\end{tabular}
    \caption{Average inflation factor generated by weighting and occurrence frequency depending on sunspot group classification.}
    \label{tab:type}
\end{table}

\subsubsection{Homogeneity of the unweighted counts}

To assess the homogeneity of the unweighted counts ${\rm SN}_u$, we compare it with the international sunspot number (SSN) { version 2.0}. We analyze the time evolution of the daily $k_d$ ratio
\begin{equation}
k_d=\frac{{\rm SSN}}{{\rm SN}_u}.
\end{equation}
The days without sunspots are excluded from these statistics since the $k_d$-value calculated with this equation would be undefined. Here we want to study the long-term stability of the unweighted counting with respect to the SSN disregarding the periods when the SSN is zero or almost zero. We thus include in this analysis only those days when the SSN is at least 11. It is clear that this $k$-value will not be exactly linked with the $k$-value determined by the WDC-SILSO but we emphasize that this is not the goal of this analysis.
In Figure \ref{fig:k-ssn} we report in black the smoothed curve of $k_d$ as a function of the year. The smoothing is done applying a running average of 50 values and allows us to better recognize whether any trends are present. Superimposed to the black curves there are three colored plots, showing the results obtained from the three main observers: Sergio Cortesi (green), Marco Cagnotti (blue) and Andrea Manna (red). 
In orange it is shown the international SSN profile divided by 500. The same smoothing procedure is applied to the international SSN. 

In order to interpret correctly the trends that can be observed in the $k_d$ value, it is important
to note that, while the original international SSN (v1.0) after 1981 used the weighted counts of Locarno, in version 2.0, this reference was replaced by a set of 15 other independent stations delivering standard unweighted counts.
The results show that the $k_d$-value oscillates around 1. { Around the minimum of the solar activity in 1986, there is a downward trend  followed by an upward trend.
 One can also notice a small increase in the $k_d$-value from 1990 to 2010, mainly affecting the main observer Cortesi. Similar long-term trends are found by \citet{ref2} when analyzing the weighted counts by Specola. One can conclude therefore that the weighting was not the primary cause of those drifts. Instead this {seems} to indicate rather that it was due to the recording of sunspots themselves, may be due to changes in the visual acuity or observing practices at the telescope.
 Then in 2011, when Cagnotti became the main observer, the $k_d$ value returns to approximately unity, confirming a return to the 1980 scale. It is also worth noting that also the $k_d$-value of Cortesi goes back to approximately 1.0 after 2011, and this would suggest that the upward trend before 2010 could hardly be explained just with a decrease of visual acuity by Cortesi. After 2015 the $k_d$ value stabilizes to 1. This is not surprising, given that from 2015 onwards, the SSN v2.0 switched to the Locarno unweighted counts as reference.} 
 
 Finally, we note that, especially during the period 2000-2010, the auxiliary observer Manna presents systematically a slightly lower $k_d$-value. This could be due to better visual acuity than the main observer. 
  \begin{figure}
   \centering
   \subfigure{\includegraphics[width=1.\columnwidth]{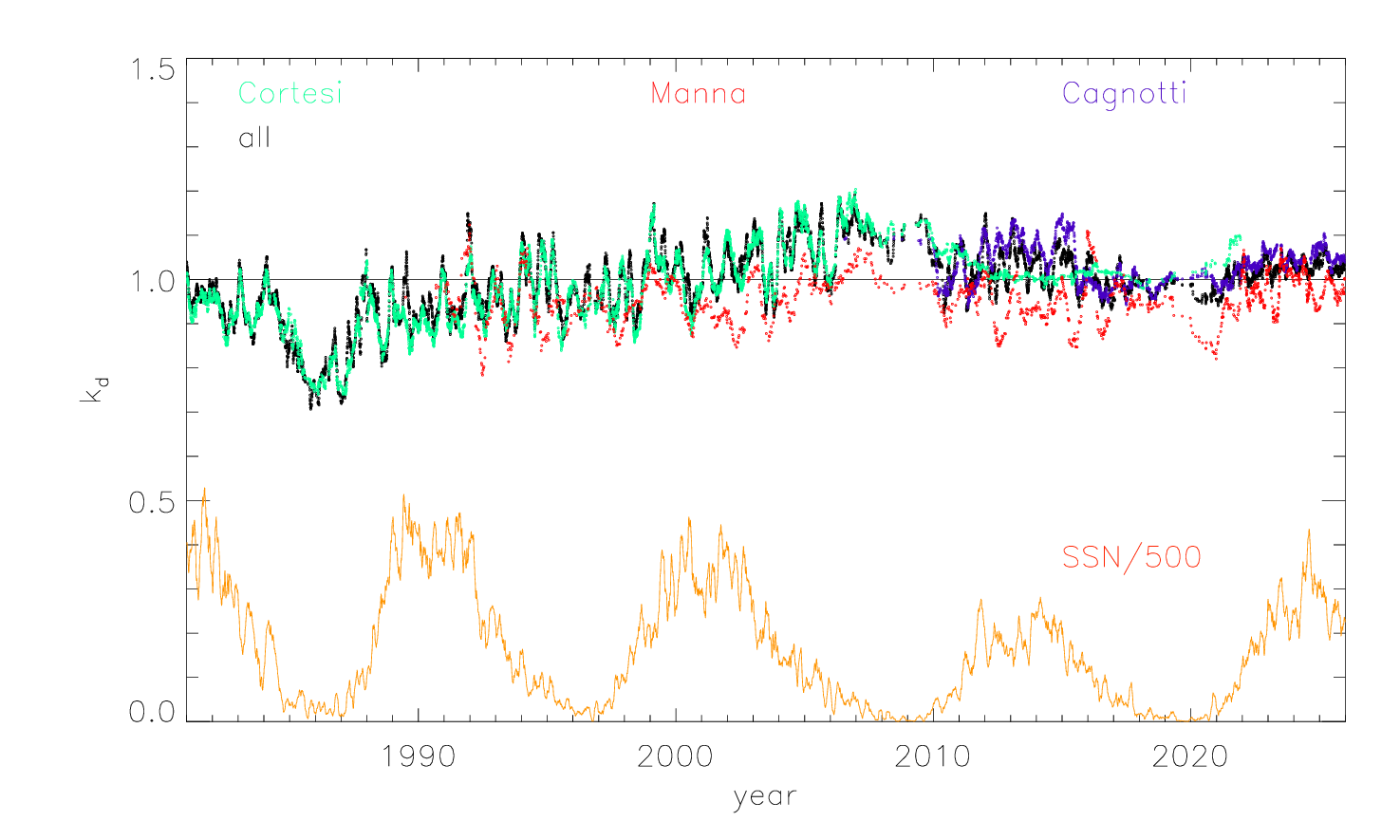}}
   \caption{ \label{fig:k-ssn} \small Evolution of the $k_d$-value with time: in black all data, in green from the observations of Cortesi, in red from Manna and in blue from Cagnotti. The profile of the international SSN number is shown in orange as reference for the solar activity. All curves are smoothed. { A horizontal line with $k_d=1$ is added to help the reader in the interpretation.}} 
   \end{figure}
The average value and the standard deviation of the $k_d$ value for each of the three main observers are reported in Table \ref{tab:k}. The data are divided into the period relative to the unweighted recounting (before August 2014) and the period when the weighted counting is done by the observer himself immediately after the execution of the sunspot drawing. It is possible to see that, with the exception for Cortesi, the $k_d$-value doesn't change in a noticeable way whether it is derived retrospectively from the drawing or if it is determined by the observer on the same day as the observation.
For Cortesi, we have however to note that he left the role of main observer in 2010 and then he did not observe so often as before. 

\begin{table}
\begin{tabular}{|c|c|c|}
 \hline
 Observer & mean $k_d$ & Standard dev. \\ \hline\hline
\multicolumn{3}{|c|}{1981 - Jul 2014}\\ \hline
  Cortesi    &    {  $ 0.978\pm 0.003$} &    0.202\\
   Manna     &   { $ 0.950\pm 0.007$}  & {   0.202}\\
 Cagnotti    &    $1.048 \pm 0.008 $  &   0.203\\ \hline\hline
\multicolumn{3}{|c|}{Aug 2014 - 2025}\\ \hline
 Cortesi    &        $1.022 \pm 0.010$  &   0.156\\
  Manna     &     $0.969  \pm 0.007$  & { 0.169}\\
 Cagnotti    &  { $1.027 \pm 0.005$}   & { 0.173}\\ \hline\hline
  \multicolumn{3}{|c|}{1981 - 2025}\\ \hline
  Cortesi    &  { $0.980 \pm 0.002$} & 0.201 \\
  Manna     &   { $0.958 \pm 0.005$} & {  0.188} \\
  Cagnotti    &   $1.034 \pm 0.004$ & 0.184 \\ 
     \hline\hline
     TOTAL & { $0.992  \pm 0.002$}&  { 0.202} \\ 
     \hline
\end{tabular}
    \caption{Mean $k_d$-value with respect to the International Sunspot Number (SSN) and its standard deviation derived from the observations by the three main observers from 1981 to 2025 using unweighted counting. Since August 2014 the counting is done by the observers routinely on the same day of the observation. Previous counts were obtained retrospectively from archived drawings.}
    \label{tab:k}
\end{table}

\section{Concluding remarks}

The digitization of the Specola Solare Ticinese sunspot drawings and records and the safe archiving at the ETH Zurich University Archives represent an important step for the preservation of the acquired historical data {that} are a benchmark for the SSN determination. At the same time, the digitized documentation is made easily accessible to the scientific community. {This will enable future studies based on machine-learning based tools, in particular for processing and extracting information from the sunspot drawings and eventually to compare them with magnetograms and with data of sunspot area coverage.}
The {production of the} sunspot group database permits detailed analysis of the acquired observations. In particular the completion of the database with the unweighted counting allows a direct quantitative comparison between the two different counting methods: { the weighted counting and the unweighted counting, the latter considered as the standard one}. {Our analysis shows that the retrospective unweighted recounting {from} the drawing does not appear to introduce any bias compared to the counting done by the observers on the same day of the observation.}
The results from an analysis performed on the dataset from 1981 to 2025 show that using weighted rather than unweighted counting, the SSN increases on average by 14.7\%.  This value is lower at very high and at very low solar activity and consistent with the values of around 17\% reported by \citet{ref15} for medium solar activity. 
The 20\% increase reported by \citet{ref15} is a bit higher than our result. An important finding reported in the present paper is that the inflation factor as a function of the sunspot number cannot be described by a simple linear fit at low SN values as proposed by \citet{ref2}. A more detailed relationship should therefore be considered for recalibrating the historical weighted counts, if a new revision of the International Sunspot Number is undertaken.
{ 
Another key outcome of our analysis concerns the trends reported by Clette and Lefèvre (2016) regarding the 1981–2013 variation in the $k$-factor related to Specola counts, derived from comparisons with other observatories. Because we find that the same trends appear in the unweighted counts based on Specola's observations, we conclude that they stem from factors inherent to sunspot recording rather than the weighting process itself.
}

We are convinced that these data are very valuable for further efforts towards the homogenization  {and future recalibrations of the sunspot number of the past 100 years}.  
{The completion of the unweighted counting also in the period 1957-1980, will allow us to analyze the inflation factor produced by the weighted counting in a period  contemporary to Waldmeier's observations.} 
  {We expect then to better understand how this counting method impacted the past reconstructions and exaggerated the amplitude of the modern solar cycles since 1947 \citep{clette14}.} { In addition it would be worth to push further the analysis towards possible temporal variations of the trends reported in this article, like the observed decreasing in the inflation factor $k_w$ for very high SN values. It would also be interesting to investigate how these trends depend on the observer and  observing practices.}

\begin{acknowledgements}

The authors would like to thank the collaborators of ETH Zurich University Archives, the DigiCenter and the ETH Data Archive, in particular Christian Huber and Evelyn Boesch. The authors acknowledge the support of the staff of the SILSO data center by providing the DigiSun software and advice, in particular to Frédéric Clette and Sabrina Bechet. The WEB interfaces for the database of the project were developed with the collaboration of Christian Skorski and Bruno Barbieri. In order to preserve the accumulated observational heritage, a five-year digitization project carried out by Eidgen\"ossische Technische Hochschule Z\"urich (ETHZ) and Associazione Specola Solare Ticinese (ASST) was completed between 2018 and 2023  with the goal of archiving, digitizing and publishing a sunspot group database. {The authors also thank the referees of the paper for constructive and useful remarks.}   This work would not have been possible without the many years of careful observations made by the sunspot observers at Specola. {We also acknowledge Francesca Marenzi and the students of Istituto Statale di Istruzione Superiore di Bisuschio for their considerable effort in performing the unweighted counting of the achieved observations. The students are 
Debora	Affri,
Alessandra	 Angì,
Federica	Angì,
Alessia	Antonioli,
Chiara	Bennardo,
Elena	Berno,
Giulia	Bonvissuto,
Sergei	Botnari,
Matteo	Calcagni,
Valentina	Capece,
Stefano	Carsi,
Emanuele	Cartamina,
Marta	Caruso,
Gabriele	Caverzasi,
Erica	Chinellato,
Riccardo	Dagrada,
Davide	Daverio,
Sergio	Di Bella,
Alberto	Disconzi,
Samuela	Ferraloro,
Letizia	Ferrario,
Alessandro	Fiori,
Paolo	Galli,
Marco	Galli,
Annapaola	Giordano,
Davide 	Girati,
Silvia M.	Giuntoli,
Alice	Guidorzi,
Alessia	Icardi,
Giulia	Lanzi,
Jacopo	Lo Presti,
Deborah	Maragno,
Gabriele	Martinelli,
Fabio	Milani,
Amal	Nader,
Michela	Nidola,
Chiara	Ogadri,
Federica	Olivieri,
M.Francesca	Orrù,
Martina	Palmeri,
Christelle	Pehe,
Marcello	Piluso,
Elisa	Ponti,
Federica	Praderio,
Simone	Raimondi,
Silvia	Ranni,
Carlotta	Rasetti,
Yasmine	Samr,
Helena	Senatore,
Roberta	Serafini,
Lorenzo	Settin,
Lorenzo	Seveso,
Giorgia	Sinigaglia,
Laura	Spanò,
Luca	Spinosi,
Karola	Talamona,
Marco	Trovato,
Kidi	Veshti and
Andrea	Volpi.

Finally,} the authors would like to dedicate this paper to the main past observer Sergio Cortesi (1932-2021).    
\end{acknowledgements}

\begin{funding}
This work was supported by the Federal Office of Meteorology and Climatology MeteoSwiss as part of Switzerland's contribution to the Global Climate Observing System (GCOS) and by Canton Ticino through the Swisslos Fund. RR acknowledges the financial support provided by SNF through the fund 200020-213147.
\end{funding}

\begin{conflictofinterest}
    The authors declare no Conflict of Interest.
\end{conflictofinterest}

\begin{dataavailability}
{ The sunspot group database is available in the Zenodo repository \citep{ref10} and on \url{https://sunspots.irsol.usi.ch/}.

The collection of the original sunspot drawings is archived at the ETH Zurich University Archives. The sunspot drawings of Specola Solare Ticinese have as reference code Hs 1304.5 and Hs 1304.6. All other sunspot drawings collected at the Swiss Federal Observatory in Zurich were assigned to the code Hs 1304.2.
The structure of the archive plan is available at the address\\
\url{https://vls.hsa.ethz.ch/client/#/en/search/archive-plan/817eaebd3efd452999e7a924dea7d47b}.

The sunspot drawings are published on e-manuscripta, the Digital platform for manuscript material from Swiss libraries and archives:  
\url{https://www.e-manuscripta.ch}. They can be found with the search key ”Sonnenfleckenzeichnung” or at the direct link\\
\url{https://www.e-manuscripta.ch/zuthsa/nav/content/1551755?s=date}. 

The Specola Solare drawings are accessible also through the web interface on \\\url{https://sunspots.irsol.usi.ch/} 
}
\end{dataavailability}


\bibliography{specola26}
}


\end{document}